\documentclass[aps,prl,reprint,superscriptaddress,floatfix]{revtex4-2}
\usepackage{amsmath,amssymb,graphicx,bm,xcolor}
\allowdisplaybreaks[1]
\usepackage[colorlinks=true,citecolor=blue!45!black,linkcolor=blue!45!black,urlcolor=blue!45!black]{hyperref}
\graphicspath{{fig/}}
\newcommand{\he}{\hbar_{\mathrm e}}
\newcommand{\lc}{\lambda_{\mathrm{cl}}}
\renewcommand{\lq}{\lambda_{\mathrm Q}}
\newcommand{\te}{t_{\mathrm E}}
\newcommand{\tf}{T_{\mathrm{fit}}}
\newcommand{\la}{\hat l}
\newcommand{\Ua}{\hat U}
\begin{document}
\raggedbottom

\title{Anomalous Classical Limit of the Quantum Lyapunov Exponent}

\author{Yu-Hang Jin}
\affiliation{Graduate School of China Academy of Engineering Physics, Beijing 100193, China}

\author{Yu Chen}
\email{ychen@gscaep.ac.cn}
\affiliation{Graduate School of China Academy of Engineering Physics, Beijing 100193, China}

\date{\today}

\begin{abstract}
The out-of-time-ordered correlator (OTOC) is widely presumed to grow at twice the classical Lyapunov exponent, \(2\lambda_{\rm cl}\), as the classical limit is approached. By resolving the OTOC on individual Floquet eigenstates, we observe an anomalous behavior in the quantum kicked rotor. Across 59 kicking strengths in \(1.2\le K\le 7\), the scrambling-rate distribution at the smallest displayed effective Planck constant peaks at the classical Lyapunov scale, with a mean relative deviation of 3.46\%, and the exponential signals in the non-chaotic region largely disappear. At intermediate kicking strengths, decreasing the effective Planck constant while extending the fitting window leads to a sharp crossover of the scrambling-rate distribution peak from above \(2\lambda_{\rm cl}\) toward \(\lambda_{\rm cl}\). We further examine the quantum baker map and the kicked Harper model. The eigenstate growth-rate distributions also peak near \(\lambda_{\rm cl}\) in the kicked Harper model and in the quantum baker map at non-power-of-two dimensions. For Gaussian wave packets, strong cancellation between diagonal and off-diagonal Floquet contributions reshapes the OTOC growth, which depends strongly on the phase-space center. These results challenge the conventional \(2\lambda_{\rm cl}\) correspondence and identify Floquet-eigenstate statistics as a route to recovering the classical Lyapunov scale.
\end{abstract}
\maketitle

\textit{Introduction.}--- The out-of-time-ordered correlator (OTOC) is nowadays a widely used diagnostic of quantum chaos~\cite{larkin,shenkerstanford,kitaev,robertsstanford,mss}, whose general form reads \(\langle [\hat{W}(t),\hat{V}]^2\rangle\), with \(\langle\cdot\rangle\) denoting a state average. Its exponential growth is associated with operator growth~\cite{xuswingle} and admits a collective-mode description in terms of scramblons~\cite{stanfordyangyao,gukitaevzhang,zhangbrownian} in many quantum chaotic models. How this quantum growth relates to classical trajectory instability, however, remains an open question. Conventionally, the commutator admits a semiclassical Poisson-bracket approximation: a classical tangent response growing as \(e^{\lc t}\) yields a squared commutator growing as \(e^{2\lc t}\)~\cite{jalabert,michel2025}. However, this \(2\lc\) limit is not found in wave-packet OTOCs of the quantum kicked rotor (QKR). Apart from the fact that the difference between the scrambling rate and twice the Lyapunov exponent fails to converge~\cite{rozenbaum}, an extra exponent also appears in the non-chaotic region~\cite{xuscaffidi,michel2026}. 

To resolve this puzzle, one must scrutinize the choice of the quantum state~\cite{steinhuber,wangwannier,meier}. A consistent semiclassical interpretation requires distinguishing wave-packet, thermal, and eigenstate-resolved OTOCs~\cite{hashimoto}. A classical phase-space point defines a single trajectory, whereas a localized wave packet has finite phase-space width. In a nonuniformly chaotic region, even nearby initial conditions can accumulate different finite-time stretching rates~\cite{tomsovic,reynoso}, and the wave packet also retains coherences between Floquet eigenstates. We therefore resolve the OTOC on individual Floquet eigenstates~\cite{wangrobnik,varikuti}, whose density matrices are stationary under stroboscopic evolution, and compare the distribution of their fitted slopes with a classical trajectory benchmark.

Applying this eigenstate-resolved protocol to the QKR, we examine growth-rate distributions across 59 kicking strengths in \(1.2\le K\le7\), using over \(10^5\) samples at multiple effective Planck constants. At the smallest effective Planck constant shown, the peak of the eigenstate growth-rate distribution lies close to the classical Lyapunov exponent across the sampled kicking strengths. The mean relative peak deviation is \(3.46\%\), and the exponential signals in non-chaotic region largely disappear.

More importantly, this near-classical scaling emerges dynamically. At intermediate kicking strengths, decreasing \(\hbar_e\) while extending the fitting window with \(t_E\) leads to a sharp crossover in the dominant peak from above \(2\lc\) toward \(\lc\).

To test whether this behavior extends beyond the QKR, we examine the quantum baker map (QBM) and the kicked Harper model (KHM). For the quantum baker map, the growth-rate distributions peak near \(\lc\) at \(N=2^{15}+2\) and \(2^{16}-4\), whereas peaks near \(2\lc\) appear at \(N=2^{15}\) and \(2^{16}\). The kicked Harper model also exhibits an eigenstate growth-rate distribution peaked near \(\lc\).

\begin{figure*}[t]
\centering
\includegraphics[width=0.88\textwidth]{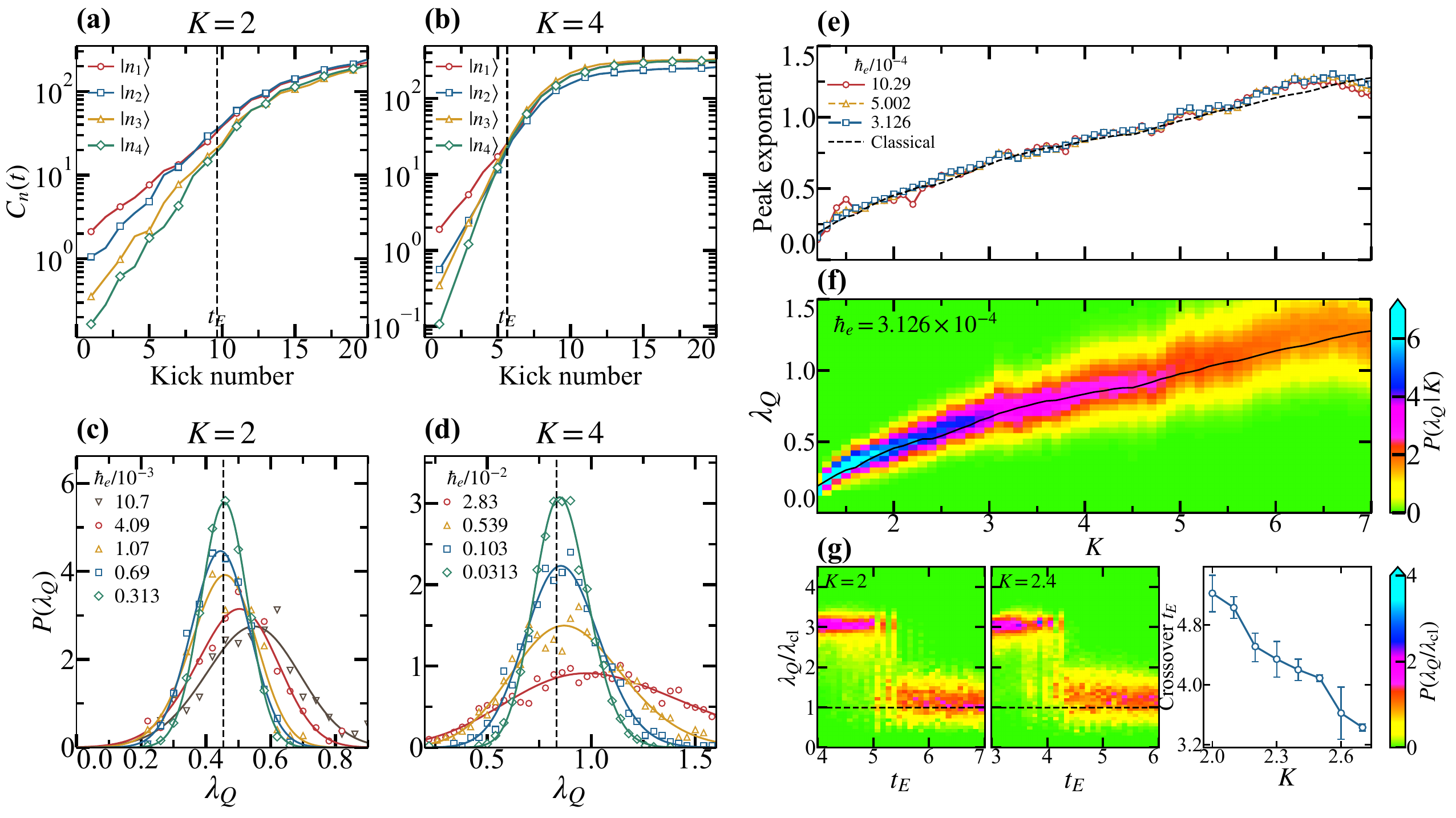}
\caption{Floquet-eigenstate momentum OTOCs of the QKR. (a,b) Four examples at \(\he\simeq 3.13\times10^{-4}\); vertical lines mark \(\te\). (c,d) Slope distributions at the indicated \(\he\), with skew-normal fits and the classical modes (vertical lines). (e,f) Fitted modes and the density at the smallest displayed \(\he\). Black curves give the classical reference. (g) Left and middle: growth-rate densities versus \(\te\) at \(K=2,2.4\), displaying \(4\le\te\le7\) and \(3\le\te\le6\), respectively. Dashed lines mark \(\lq/\lc=1\). Right: dominant-peak crossover time versus \(K\); error bars span the switching intervals described in the Supplemental Material.}\label{fig:rotor}
\end{figure*}

Finally, we address why conventional wave-packet OTOCs fail to capture this limit. For wave packets in the QKR, the Floquet-basis decomposition shows that large diagonal and off-diagonal terms can nearly cancel, making the wave-packet OTOC sensitive to its initial center. Together, a more converging result emerges for semi-classical OTOCs, but is largely a surprise with single Lyapunov exponent rather than twice.

\begin{figure}[!tbp]
\centering
\includegraphics[width=\columnwidth]{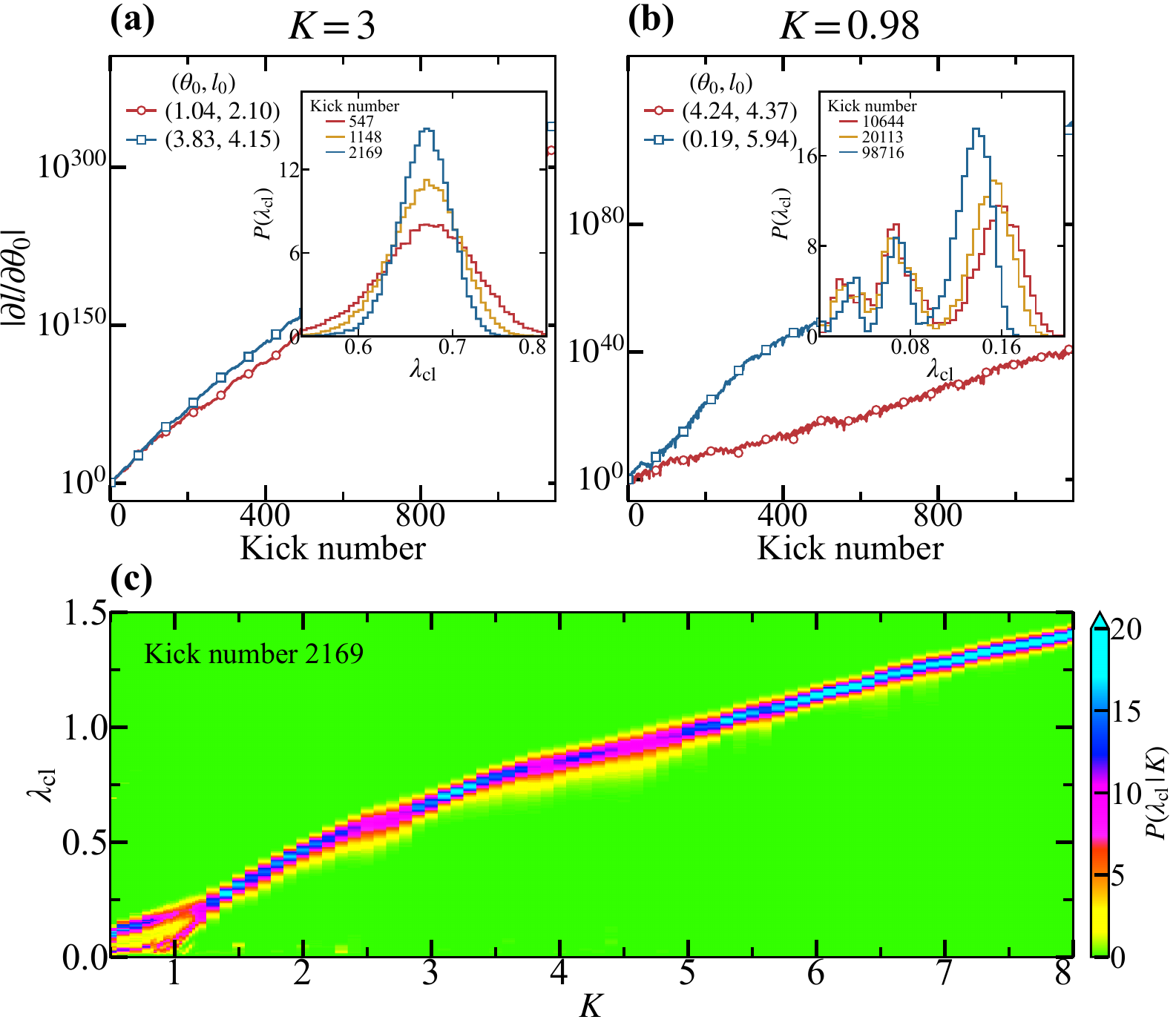}
\caption{Classical rotor benchmark. (a,b) Momentum sensitivity for two initial conditions each at \(K=3\) and \(0.98\), with finite-time rate distributions in the insets. (c) Conditional density at 2169 kicks.}\label{fig:classical}
\end{figure}

\textit{Observable and fitting protocol.}---Let \(\hat l\) be dimensionless momentum and \(\hat\theta\) the angle. For physical moment of inertia \(I\), kick period \(T\), and impulse strength \(K_{\rm phys}\), the QKR model is~\cite{casati}
\begin{equation}
\hat H(t) = \frac{\hat L^2}{2I} + K_{\rm phys} \cos\hat \theta \sum_{\ell\in\mathbb{Z}} \delta(t - \ell T).
\end{equation}
 we set \(l=LT/I\), \(K=K_{\rm phys}T/I\), and \(\he=\hbar T/I\). We use the one-kick unitary~\cite{izrailev}
\begin{equation}
\Ua=e^{-i\la^2/(2\he)}e^{-iK\cos\hat\theta/\he}.
\end{equation}
Its eigenstates satisfy \(\Ua|n\rangle=e^{-i\phi_n}|n\rangle\). The periodic momentum grid has even dimension \(N\) and \(\he=4\pi M/N\), with coprime integers \(M,N\)~\cite{changshi,yin}. With time \(t\) in kicks, define
\begin{equation}
\hat A(t)=-[\la(t),\la]^2,\qquad
C_n(t)=\langle n|\hat A(t)|n\rangle .
\end{equation}
Here \(\la(t)=\Ua^{-t}\la\Ua^t\). For the Harper and baker maps below, we use the same eigenstate-resolved momentum OTOC, with \(\la\) replaced by \(\hat p\) and \(\Ua\) by the corresponding one-step unitary. Typical dynamics is shown in Fig.~\ref{fig:rotor}(a) and (b).  The rate \(\lq\) is the slope of \(\ln C_n(t)\) over kicks \(1,\ldots,\tf\). We histogram the slopes of positive, finite traces with Pearson coefficient \(r>0.99\). The QKR endpoint is set at ${\cal O}(t_E)$~\cite{supp}. The statistics of the distribution of $\lq$ of different $\he$ are shown in Fig.~\ref{fig:rotor}(c) and (d). From the statistical distribution, one can find the distribution narrows in $\he\rightarrow 0$ limit and the tendency is approaching $\lc$. The whole distribution for $\lq$ of different kicking strength $K$ at fixed small $\he=4\pi/40200 \approx 0.000313$ are shown in Fig.~\ref{fig:rotor}(f). A comparison between the peak of $\lq$ and the classical $\lc$ are shown in Fig.~\ref{fig:rotor}(e). The classical reference \(\lc\) is the fitted mode of the screened finite-time standard-map sensitivity distribution at around $10^5$ kicks (shown in Fig.~\ref{fig:classical}(c)). The typical instability dynamics of Lyapunov exponent distribution over phase space is shown in Fig.~\ref{fig:classical}(a) and (b). Multimodal finite-time Lyapunov distributions have been associated with stickiness and island hierarchies in mixed phase spaces~\cite{szezech,harle}.

\textit{Sharp transition in $\lq$ distribution in $\he$.}---Figure~\ref{fig:rotor}(g) show a sharp crossover of the $\lq$ distribution from around 3$\lc$ to $\lc$ (almost a step function).  In the last subfigure in (g), we show the ``transition" Ehrenfest time as a function of $K$. The reason for this sharp crossover is unknown. This abrupt jump reveals an unexpectedly rich semiclassical structure in the distribution of scrambling rates \(\lambda_Q\).

\begin{figure}[!tbp]
\centering
\includegraphics[width=\columnwidth]{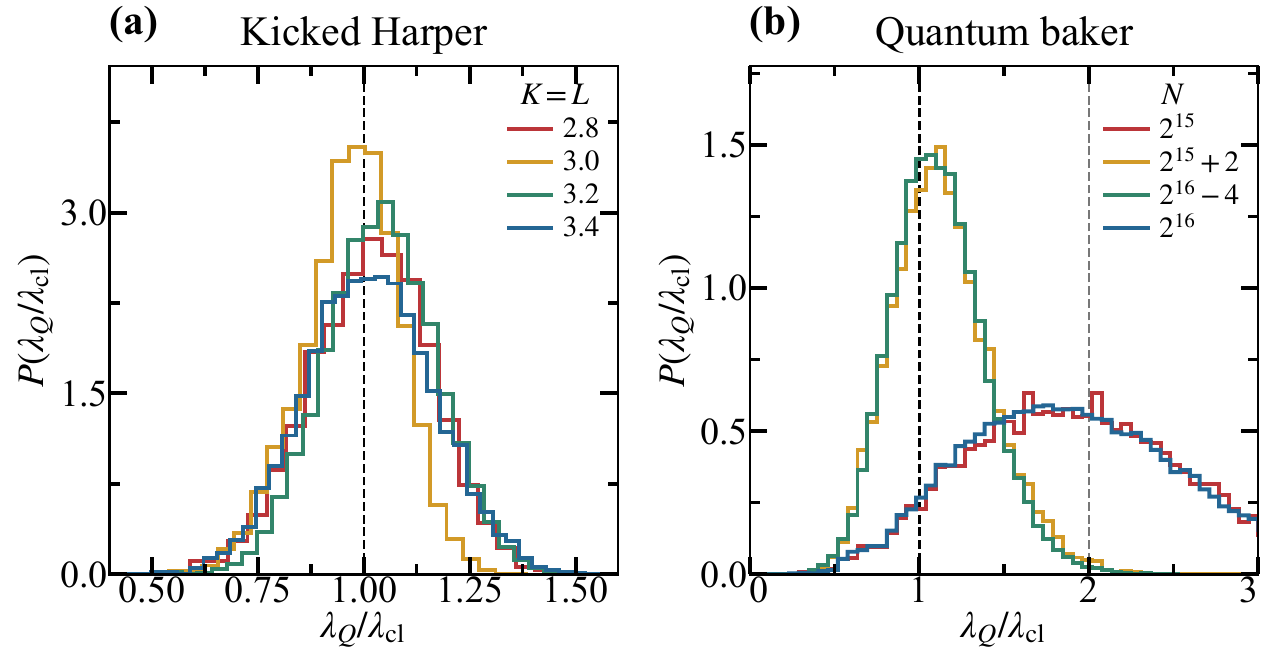}
\caption{Momentum OTOC slope histograms in (a) the kicked Harper map at \(K=L=2.8,3.0,3.2,3.4\) and \(N=40200\), and (b) the Saraceno baker map at the four indicated dimensions. Vertical guides mark the classical scale (black) and twice that scale (gray). The baker endpoint is five kicks.}\label{fig:maps}
\end{figure}

\textit{Kicked Harper map.}---To test how universal of this $\lq$ distribution is, we shift to other models. With the kick period set to unity, the Hamiltonian is \(\hat H_{\mathrm H}(t)=L\cos\hat p+K\cos\hat\theta\sum_{j\in\mathbb Z}\delta(t-j)\), where \(L\) and \(K\) are the strengths of the free evolution and the kicks, respectively~\cite{leboeuf,artuso}. With \(\hat U_H=e^{-iL\cos\hat p/\he}e^{-iK\cos\hat\theta/\he}\), we evaluate \(C_n(t)\) in each Floquet eigenstate, using \(\hat p(t)=\hat U_H^{-t}\hat p\hat U_H^t\). We impose periodic boundary conditions in both coordinates on a \(2\pi\times2\pi\) phase-space torus, with \(\he=2\pi/N\). In Fig.~\ref{fig:maps}(a), the four screened momentum-OTOC distributions cluster near their respective classical references at \(\he=2\pi/40200\). The endpoints are \(6,6,5,4\) kicks in order of increasing \(K=L\). The Supplemental Material provides the corresponding eigenstate OTOC dynamics and growth-rate distributions at additional dimensions~\cite{supp}.

\textit{Quantum baker map.}---The classical two-strip map stretches the unstable coordinate by two each kick, with \(\lc=\ln 2\) away from the cuts~\cite{balazs1987,balazs}. Its Saraceno quantization~\cite{saraceno} is defined by the unitary \(\hat B_N=G_N^\dagger\operatorname{diag}(G_{N/2},G_{N/2})\), where \(G_N\) is the antiperiodic discrete Fourier matrix, with \(\he=2\pi/N\) on the \(2\pi\times2\pi\) phase-space torus. Growth at the classical Lyapunov scale has previously been obtained for projector-based, trace-averaged OTOCs of the baker map~\cite{lakshminarayan}. Here we evaluate the momentum OTOC in each eigenstate of \(\hat B_N\), with \(\hat p(t)=\hat B_N^{-t}\hat p\hat B_N^t\). Power-of-two dimensions are known to support distinctive eigenstate structures in the quantum baker map~\cite{meenakshi}. For \(N=2^{15}\) and \(2^{16}\), fitting the eigenstate momentum OTOCs over kicks 1--5 yields growth-rate distributions with pronounced peaks near \(2\lc\). For dimensions \(N=2^{15}+2\) and \(2^{16}-4\), the distributions show a stronger peak near the single-exponent scale [Fig.~\ref{fig:maps}(b)]. All dimensions considered here quantize the same classical baker map and use identical antiperiodic boundary conditions. For fitting windows ending at \(t_E=\log_2N\), the distribution peak shifts from approximately \(1.53\lc\) at \(N=2^{13}\) to \(1.01\lc\) at \(N=2^{17}\). The Supplemental Material presents growth-rate distributions across additional power-of-two and non-power-of-two dimensions for several fitting windows, together with representative eigenstate OTOC dynamics~\cite{supp}.

\begin{figure}[!tbp]
\centering
\includegraphics[width=\columnwidth]{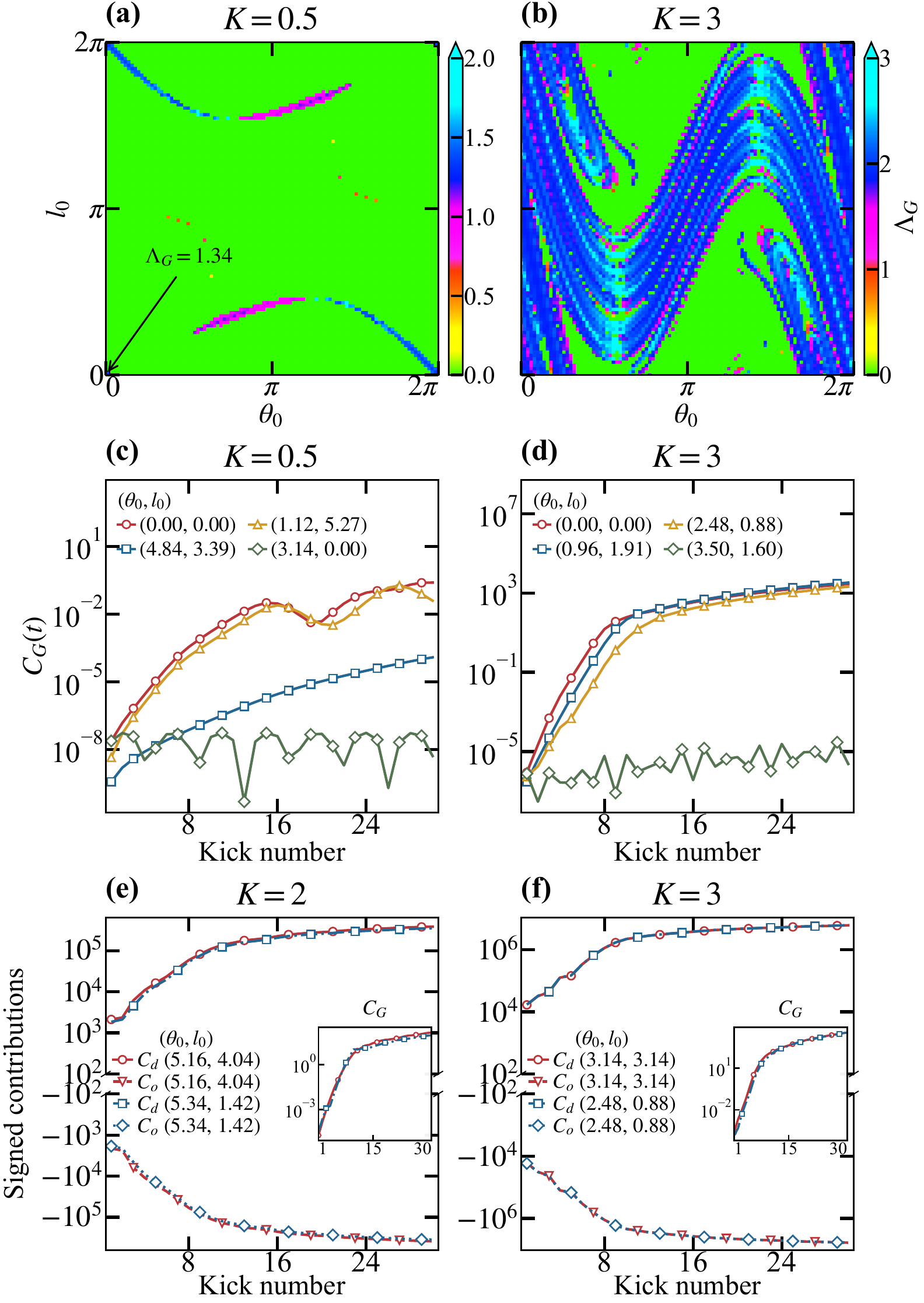}
\caption{Gaussian wave-packet momentum OTOCs. (a,b) Early fitted growth rates \(\Lambda_G\) versus wave-packet center at \(K=0.5,3\), \(\he\simeq5.00\times10^{-4}\). Zero color denotes unresolved early exponential growth. (c,d) Selected wave-packet traces at \(\he\simeq3.13\times10^{-4}\). (e,f) Signed components at \(K=2,3\), \(\he\simeq0.005\); insets show their much smaller positive sum. The wave-packet width parameter is \(\sigma=\sqrt{\he}\).}\label{fig:packet}
\end{figure}
\textit{Wave packets retain Floquet coherences.}---A localized Gaussian wave packet \(|G\rangle=\sum_n c_n|n\rangle\), with \(c_n=\langle n|G\rangle\), samples the same operator through
\begin{equation}
\begin{aligned}
C_G(t)&=C_{\rm d}(t)+C_{\rm o}(t),\qquad
C_{\rm d}(t)=\sum_n |c_n|^2 C_n(t),\\
C_{\rm o}(t)&=\sum_{m\ne n}c_m^*c_n
                    \langle m|\hat A(t)|n\rangle .
\end{aligned}
\end{equation}
Here \(C_{\rm d}\) and \(C_{\rm o}\) are the diagonal and off-diagonal contributions to the wave-packet OTOC in the Floquet eigenbasis, respectively. The off-diagonal term contains coherences between distinct Floquet eigenstates and is therefore referred to as the coherent contribution.

The wave-packet maps and traces in Fig.~\ref{fig:packet}(a--d) show that the early growth rate \(\Lambda_G\) depends on the initial center. In Fig.~\ref{fig:packet}(e,f), the positive diagonal term and the negative coherent term nearly cancel, leaving a much smaller wave-packet OTOC. This time-dependent cancellation reshapes the growth of their sum, yielding a wave-packet growth rate \(\Lambda_G\) that differs from that of the diagonal contribution alone. Additional centers exhibit the same cancellation behavior~\cite{supp}.

\textit{Discussion and conclusion.}---In the QKR and the KHM, the eigenstate growth-rate distributions peak near the classical Lyapunov exponent. A similar peak occurs at the non-power-of-two dimensions considered for the QBM. The QKR distributions also exhibit a sharp crossover from higher growth rates toward \(\lc\) as \(\hbar_e\) decreases. The wave-packet decomposition reveals strong cancellation between diagonal and coherent contributions, highlighting the role of Floquet coherence in the dependence on the initial wave-packet center.

These results motivate the conjecture that a single-exponent peak is a general feature of chaotic Floquet eigenstates under suitable Ehrenfest-scaled observation windows.

An important next step is to identify the mechanism that selects the near-classical growth-rate peak in Floquet eigenstates. A semiclassical theory connecting eigenstate phase-space structure with OTOC growth could explain both this correspondence and the sharp crossover observed in the QKR.

\begin{acknowledgments}
This work is supported by the National Key R\&D Program of China (Grant No.\ 2022YFA1405302), the National Natural Science Foundation of China (Grant No.\ 12675031 and No.\ 12174358), and NSAF (Grant No.\ U2330401).
\end{acknowledgments}


\begin{thebibliography}{99}
\bibitem{larkin} A. I. Larkin and Yu. N. Ovchinnikov, \textit{Quasiclassical Method in the Theory of Superconductivity}, \href{https://jetp.ras.ru/cgi-bin/e/index/e/28/6/p1200?a=list}{Sov. Phys. JETP \textbf{28}, 1200--1205 (1969)}.
\bibitem{shenkerstanford} S. H. Shenker and D. Stanford, \textit{Black holes and the butterfly effect}, \href{https://doi.org/10.1007/JHEP03(2014)067}{J. High Energy Phys. \textbf{03} (2014), 067}.
\bibitem{kitaev} A. Kitaev, \textit{Hidden correlations in the Hawking radiation and thermal noise}, \href{https://online.kitp.ucsb.edu/online/joint98/kitaev/}{KITP theory seminar, 12 February 2015 (recorded talk)}.
\bibitem{robertsstanford} D. A. Roberts and D. Stanford, \textit{Diagnosing Chaos Using Four-Point Functions in Two-Dimensional Conformal Field Theory}, \href{https://doi.org/10.1103/PhysRevLett.115.131603}{Phys. Rev. Lett. \textbf{115}, 131603 (2015)}.
\bibitem{mss} J. Maldacena, S. H. Shenker, and D. Stanford, \textit{A bound on chaos}, \href{https://doi.org/10.1007/JHEP08(2016)106}{J. High Energy Phys. \textbf{08} (2016), 106}.
\bibitem{xuswingle} S. Xu and B. Swingle, \textit{Locality, Quantum Fluctuations, and Scrambling}, \href{https://doi.org/10.1103/PhysRevX.9.031048}{Phys. Rev. X \textbf{9}, 031048 (2019)}.
\bibitem{stanfordyangyao} D. Stanford, Z. Yang, and S. Yao, \textit{Subleading Weingartens}, \href{https://doi.org/10.1007/JHEP02(2022)200}{J. High Energy Phys. \textbf{02} (2022), 200}.
\bibitem{gukitaevzhang} Y. Gu, A. Kitaev, and P. Zhang, \textit{A two-way approach to out-of-time-order correlators}, \href{https://doi.org/10.1007/JHEP03(2022)133}{J. High Energy Phys. \textbf{03} (2022), 133}.
\bibitem{zhangbrownian} P. Zhang, \textit{Information scrambling and entanglement dynamics of complex Brownian Sachdev--Ye--Kitaev models}, \href{https://doi.org/10.1007/JHEP04(2023)105}{J. High Energy Phys. \textbf{04} (2023), 105}.
\bibitem{jalabert} R. A. Jalabert, I. Garc\'ia-Mata, and D. A. Wisniacki, \textit{Semiclassical theory of out-of-time-order correlators for low-dimensional classically chaotic systems}, \href{https://doi.org/10.1103/PhysRevE.98.062218}{Phys. Rev. E \textbf{98}, 062218 (2018)}.
\bibitem{michel2025} T. R. Michel, J. D. Urbina, and P. Schlagheck, \textit{Quasiclassical theory of out-of-time-ordered correlators}, \href{https://doi.org/10.1088/1751-8121/ade57d}{J. Phys. A: Math. Theor. \textbf{58}, 275303 (2025)}.
\bibitem{rozenbaum} E. B. Rozenbaum, S. Ganeshan, and V. Galitski, \textit{Lyapunov Exponent and Out-of-Time-Ordered Correlator's Growth Rate in a Chaotic System}, \href{https://doi.org/10.1103/PhysRevLett.118.086801}{Phys. Rev. Lett. \textbf{118}, 086801 (2017)}.
\bibitem{xuscaffidi} T. Xu, T. Scaffidi, and X. Cao, \textit{Does Scrambling Equal Chaos?}, \href{https://doi.org/10.1103/PhysRevLett.124.140602}{Phys. Rev. Lett. \textbf{124}, 140602 (2020)}.
\bibitem{michel2026} T. R. Michel, M. Steinhuber, J. D. Urbina, and P. Schlagheck, \textit{Scrambling at the genesis of chaos}, \href{https://doi.org/10.1103/p978-5r2s}{Phys. Rev. E \textbf{114}, 034213 (2026)}.
\bibitem{steinhuber} M. Steinhuber, P. Schlagheck, J. D. Urbina, and K. Richter, \textit{Dynamical transition from localized to uniform scrambling in locally hyperbolic systems}, \href{https://doi.org/10.1103/PhysRevE.108.024216}{Phys. Rev. E \textbf{108}, 024216 (2023)}.
\bibitem{wangwannier} Z. Wang, J. Feng, and B. Wu, \textit{Microscope for quantum dynamics with Planck cell resolution}, \href{https://doi.org/10.1103/PhysRevResearch.3.033239}{Phys. Rev. Research \textbf{3}, 033239 (2021)}.
\bibitem{meier} F. Meier, M. Steinhuber, J. D. Urbina, D. Waltner, and T. Guhr, \textit{Signatures of the interplay between chaos and local criticality on the dynamics of scrambling in many-body systems}, \href{https://doi.org/10.1103/PhysRevE.107.054202}{Phys. Rev. E \textbf{107}, 054202 (2023)}.
\bibitem{hashimoto} K. Hashimoto, K. Murata, and R. Yoshii, \textit{Out-of-time-order correlators in quantum mechanics}, \href{https://doi.org/10.1007/JHEP10(2017)138}{J. High Energy Phys. \textbf{10} (2017), 138}.
\bibitem{tomsovic} S. Tomsovic and A. Lakshminarayan, \textit{Fluctuations of finite-time stability exponents in the standard map and the detection of small islands}, \href{https://doi.org/10.1103/PhysRevE.76.036207}{Phys. Rev. E \textbf{76}, 036207 (2007)}.
\bibitem{reynoso} M. A. Prado Reynoso, G. J. Delben, M. Schlesinger, and M. W. Beims, \textit{Finite-time Lyapunov fluctuations and the upper bound of classical and quantum out-of-time-ordered expansion rate exponents}, \href{https://doi.org/10.1103/PhysRevE.106.L062201}{Phys. Rev. E \textbf{106}, L062201 (2022)}.
\bibitem{wangrobnik} Q. Wang and M. Robnik, \textit{Characterizing the mixed eigenstates in kicked top model through the out-of-time-order correlator}, \href{https://doi.org/10.1103/sswt-lbgv}{Phys. Rev. E \textbf{112}, 054202 (2025)}.
\bibitem{varikuti} N. D. Varikuti and V. Madhok, \textit{Out-of-time ordered correlators in kicked coupled tops: Information scrambling in mixed phase space and the role of conserved quantities}, \href{https://doi.org/10.1063/5.0191140}{Chaos \textbf{34}, 063124 (2024)}.
\bibitem{casati} G. Casati, B. V. Chirikov, F. M. Izrailev, and J. Ford, \textit{Stochastic behavior of a quantum pendulum under a periodic perturbation}, in \textit{Stochastic Behavior in Classical and Quantum Hamiltonian Systems}, edited by G. Casati and J. Ford, \href{https://doi.org/10.1007/BFb0021757}{Lecture Notes in Physics \textbf{93}, 334--352 (Springer, Berlin, 1979)}.
\bibitem{izrailev} F. M. Izrailev, \textit{Simple models of quantum chaos: Spectrum and eigenfunctions}, \href{https://doi.org/10.1016/0370-1573(90)90067-C}{Phys. Rep. \textbf{196}, 299--392 (1990)}.
\bibitem{changshi} S.-J. Chang and K.-J. Shi, \textit{Evolution and exact eigenstates of a resonant quantum system}, \href{https://doi.org/10.1103/PhysRevA.34.7}{Phys. Rev. A \textbf{34}, 7--22 (1986)}.
\bibitem{yin} C. Yin, Y. Chen, and B. Wu, \textit{Wannier basis method for the Kolmogorov-Arnold-Moser effect in quantum mechanics}, \href{https://doi.org/10.1103/PhysRevE.100.052206}{Phys. Rev. E \textbf{100}, 052206 (2019)}.
\bibitem{szezech} J. D. Szezech Jr., S. R. Lopes, and R. L. Viana, \textit{Finite-time Lyapunov spectrum for chaotic orbits of non-integrable Hamiltonian systems}, \href{https://doi.org/10.1016/j.physleta.2004.12.058}{Phys. Lett. A \textbf{335}, 394--401 (2005)}.
\bibitem{harle} M. Harle and U. Feudel, \textit{Hierarchy of islands in conservative systems yields multimodal distributions of FTLEs}, \href{https://doi.org/10.1016/j.chaos.2005.09.031}{Chaos Solitons Fractals \textbf{31}, 130--137 (2007)}.
\bibitem{leboeuf} P. Leboeuf, J. Kurchan, M. Feingold, and D. P. Arovas, \textit{Phase-space localization: Topological aspects of quantum chaos}, \href{https://doi.org/10.1103/PhysRevLett.65.3076}{Phys. Rev. Lett. \textbf{65}, 3076--3079 (1990)}.
\bibitem{artuso} R. Artuso, G. Casati, and D. L. Shepelyansky, \textit{Fractal spectrum and anomalous diffusion in the kicked Harper model}, \href{https://doi.org/10.1103/PhysRevLett.68.3826}{Phys. Rev. Lett. \textbf{68}, 3826--3829 (1992)}.
\bibitem{balazs1987} N. L. Balazs and A. Voros, \textit{The Quantized Baker's Transformation}, \href{https://doi.org/10.1209/0295-5075/4/10/001}{Europhys. Lett. \textbf{4}, 1089--1094 (1987)}.
\bibitem{balazs} N. L. Balazs and A. Voros, \textit{The quantized Baker's transformation}, \href{https://doi.org/10.1016/0003-4916(89)90259-5}{Ann. Phys. \textbf{190}, 1--31 (1989)}.
\bibitem{saraceno} M. Saraceno, \textit{Classical structures in the quantized baker transformation}, \href{https://doi.org/10.1016/0003-4916(90)90367-W}{Ann. Phys. \textbf{199}, 37--60 (1990)}.
\bibitem{lakshminarayan} A. Lakshminarayan, \textit{Out-of-time-ordered correlator in the quantum bakers map and truncated unitary matrices}, \href{https://doi.org/10.1103/PhysRevE.99.012201}{Phys. Rev. E \textbf{99}, 012201 (2019)}.
\bibitem{meenakshi} N. Meenakshisundaram and A. Lakshminarayan, \textit{Multifractal eigenstates of quantum chaos and the Thue-Morse sequence}, \href{https://doi.org/10.1103/PhysRevE.71.065303}{Phys. Rev. E \textbf{71}, 065303(R) (2005)}.
\bibitem{supp} See Supplemental Material for details.
\end{thebibliography}
\end{document}